# Global Photovoltaic Field Degradation Analysis from an Open Dataset Built by Large Language Model Literature Mining

Baojie Li[1], Dirk Jordan[2], Martin Springer[2], Rajiv Daxini[2], Darren Chin[1], Md Habibur Rahman[1], Anubhav Jain[1]

1 Energy Technologies Area, Lawrence Berkeley National Laboratory, Berkeley, CA, USA
2 National Laboratory of the Rockies, Golden, CO, USA

**Abstract:**

Field degradation determines the long-term energy yield, economics, and reliability of photovoltaic (PV) systems. However, existing studies have limited geographic coverage, rely partly on proprietary data, and offer limited insight into the factors associated with degradation. We develop a large language model (LLM)-enabled literature mining and validation pipeline to establish an open-source PV field degradation dataset of 2,113 records from 655 publications across 77 countries and regions, the broadest geographic coverage to date. Each record contains 65 fields covering installation, module, system, field performance, and failure information. Extraction accuracy, evaluated against a reference dataset curated through independent LLM-based re-extraction and manual correction, averages 97.5% across key fields. For studies longer than one year without reversible losses, the median degradation rate is -0.97%/year (mean -1.36%/year), with similar medians for module-level and system-level studies. After adjusting for other factors, PV technology, reported faults, and climate show the clearest associations with degradation rate, whereas study duration, mounting type, and study scope show weak or no association. Thin-film technologies (CIGS and CdTe) exhibit substantially higher median degradation rates (-1.6 to -1.7%/year) than crystalline silicon (-0.7 to -0.8%/year), and PID and cracking are associated with the most negative rates among reported faults. Across PV degradation climate zones, median rates become more negative from -0.49%/year in temperature zone T3 to -1.40%/year in T7. The dataset provides a global evidence base for benchmarking PV degradation across technologies, climates, and fault conditions, supporting PV system planning and reliability assessment.

## 1 Introduction

By the end of 2025, global cumulative installed PV capacity had approached 3 TW, with an estimated 698 GW added, accounting for more than 75% of all newly installed renewable power capacity in 2025 [1]. The International Energy Agency (IEA) projects that solar PV will contribute approximately 80% of global renewable capacity growth through 2030 [2]. As a result, an increasing share of the world's electricity supply will depend on the long-term performance and reliability of field-deployed PV modules.

For field-deployed PV modules, the degradation rate, defined as the annual decline in power output, is the primary metric for assessing long-term performance [3]. It directly determines lifetime energy yield and strongly influences the levelized cost of energy (LCOE), internal rate of return, and project bankability [4], [5]. It also determines whether a system maintains the 80% power-retention threshold that underpins the 25-to-30-year performance warranties offered by manufacturers [6]. Consequently, accelerated or unexpected degradation shortens system lifetime, increases the LCOE, and reduces the economic returns that support project financing and warranty commitments [7]. Therefore, accurate, representative, and up-to-date knowledge of field degradation and its driving factors is essential for reliable energy yield prediction, financial modeling, and the development of more durable PV modules. Two related quantities are reported under this name: the module degradation rate, derived from repeated power measurements at standard test conditions, and the system performance loss rate (PLR), derived from energy yield or performance ratio and therefore also including losses in inverters, wiring, and other system components [8]. The dataset records both and distinguishes them by study scope.

Global field degradation has historically been quantified through meta-studies that aggregate published field measurements. Jordan and Kurtz [7] assembled nearly 2,000 reported rates (median of roughly −0.5 %/year), and Jordan et al. [9] expanded this corpus to more than 11,000 rates from nearly 200 studies across 40 countries, establishing the widely cited −0.5 to −0.6 %/year median for crystalline silicon. Other reviews have consolidated reported rates and analysis methods across module types and operating conditions [10], [11]. Two recent syntheses have updated this picture: Straub-Mück et al. [12] meta-analyzed 610 observations from 80 studies (median −0.94 %/year), and Chen et al. [13] compiled 1,609 rates from 168 articles published in 2019–2024 (median −1.00 %/year).

These studies share several limitations. First, the largest corpora draw substantially on internal or proprietary fleet data, limiting transparency and reproducibility. Second, their geographic coverage is limited to about 27–46 countries. However, according to the IRENA report [14] , PV systems have been installed in 216 countries and territories worldwide, of which 127 have more than 100 MW and 68 more than 1 GW of cumulative capacity. Coverage of current studies cannot support a truly global analysis, especially to understand how degradation varies across the full range of climates. Third, the factors associated with degradation have received limited analysis: most studies summarize rates per technology or climate without accounting for the other factors. Going further, Straub-Mück et al. [12] analyzed 29 moderators jointly in a weighted linear meta-regression, with four Köppen–Geiger climate classes and a single defect indicator. A larger dataset with PV-specific climate zones and individual failure modes allows these comparisons to be made in more detail. Therefore, the PV community lacks an openly reproducible, global view of field degradation and a clear understanding of the factors associated with the degradation rate.

One obstacle to such a global synthesis is that the relevant data are dispersed across thousands of heterogeneous publications and embedded in unstructured text, tables, and figures. Extracting them has traditionally required labor-intensive manual work, which has constrained both the scale and the depth of prior compendiums. Large language models (LLMs) now offer a route past this bottleneck. Recent work has demonstrated that LLMs can extract structured records from scientific text with high flexibility and minimal task-specific engineering [15]. Within the solar energy domain, LLMs have been applied to power forecasting [16], image-based fault diagnosis [17], and the literature mining of PV device parameters and synthesis conditions, including automated extraction of perovskite and organic-photovoltaic performance metrics for downstream materials discovery [18], [19].

Building on this capability, we develop a multimodal LLM-based pipeline that extracts and validates field degradation data from full-text PDFs, including the figures and tables that frequently carry the degradation data. The pipeline returns normalized, validated records, describing the installation, module, system, field performance, data quality, faults, and reversible losses. Each record provides a much richer description than the records in prior compendiums, which typically captured only degradation rate, technology, and climate or location. We then compare degradation rates across PV technologies, PV-specific climate zones, study durations, and author-attributed faults, with paper-level confidence intervals, and check with a regression on the main recorded factors whether each pattern persists after adjusting for the others. We also compare technologies measured at the same site, or one technology across climate zones, within individual studies to limit differences in measurement and analysis methods.

In this work, we: 1) Develop an LLM-enabled pipeline to systematically extract and validate PV field degradation data from the literature, achieving an average extraction accuracy of 97.5% across key data fields, with the extraction prompts openly available; 2) Establish an open-source database comprising 2,113 degradation records from 655 publications across 77 countries and regions, providing the broadest geographic coverage of PV field degradation data to date; 3) Using PV-specific climate zones and individual fault types, show that, after adjusting for the other factors in the model, PV technology, reported faults, and climate zone have the clearest associations with the degradation rate, whereas study duration, mounting type, and study scope have weak or no association; 4) Quantify the overall distribution of reported PV degradation rates, with a median of −0.97%/year (mean: −1.36%/year) for studies longer than one year without reversible losses, compared with a median of −0.79%/year (mean: −1.08%/year) for records without reported faults; and 5) Identify key factor-dependent degradation patterns, revealing that thin-film technologies (CIGS and CdTe) exhibit substantially higher degradation rates than crystalline silicon, degradation rates become more negative from temperature zone T3 to T7, and potential-induced degradation (PID) and cracking are associated with the most negative rates.

# 2 LLM-enabled dataset construction

The database is constructed through the four-stage workflow shown in Fig. 1: publications are retrieved by keyword search and abstract screening (Section 2.1), structured field-performance data are extracted from full texts using large language models (Section 2.2), the extracted records are validated against the source PDFs and their accuracy is evaluated against a reference dataset (Section 2.3), and the validated records are filtered by field availability to retain the complete set for analysis (Section 2.4).

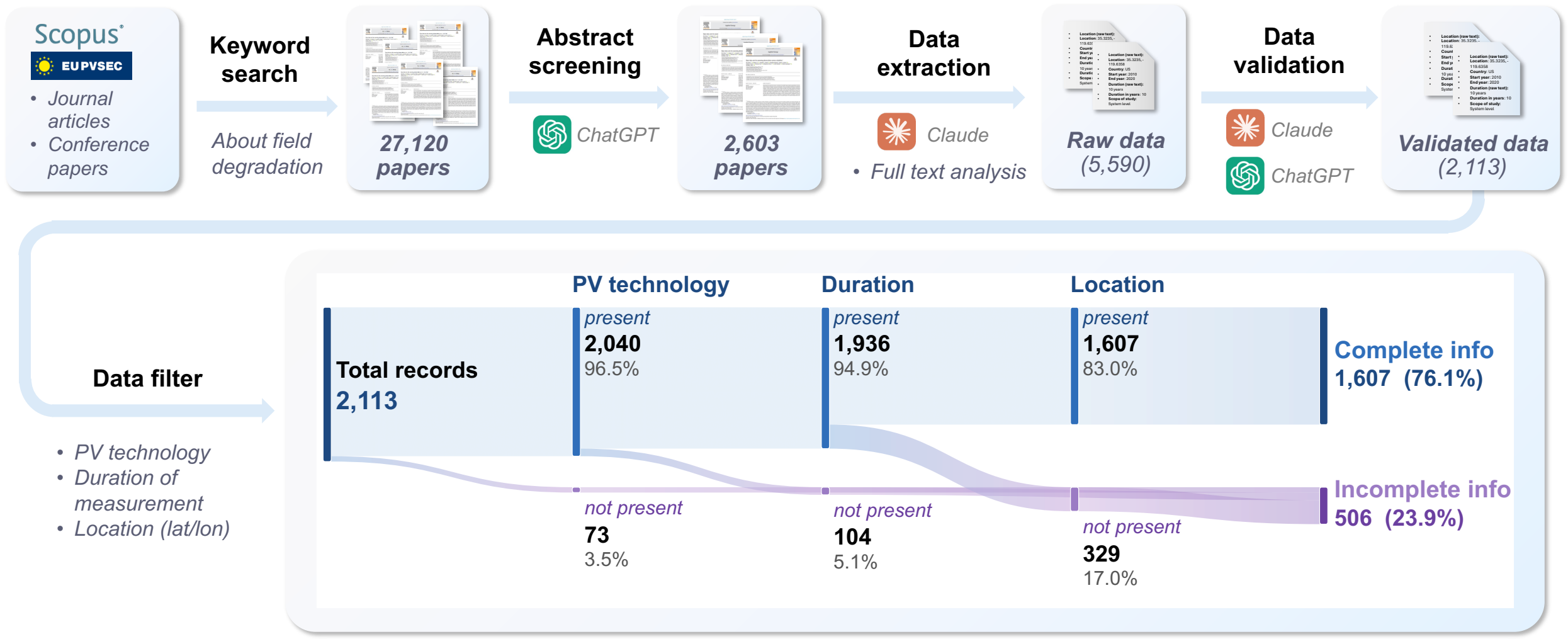

Fig. 1 **Data collection and processing pipeline.** Papers were retrieved from Scopus and the EU PVSEC proceedings by keyword search (27,120 papers) and abstract screening (2,603 papers). Claude Opus 5.5 extracted 5,590 raw records from the full texts. After validation against the PDFs by Claude Opus 5.5, an independent cross-check by GPT-6.1 Sol and manual correction with 2,113 validated records retained. The Sankey diagram shows sequential filtering of these 2,113 records by PV technology, duration and location, retaining 1,607 records with complete information.

## 2.1 Paper search and download

Raw publications were retrieved from Scopus and European Photovoltaic Solar Energy Conference (EU PVSEC) using keyword-based searches covering journal articles, conference proceedings, and book chapters from major publishers (e.g., IEEE, Elsevier, Wiley, MDPI). The search strategy consisted of three components: (1) photovoltaic-related terms (e.g., photovoltaic, PV, solar); (2) PV device terms (e.g., module, panel, system), excluding cell-level studies; and (3) degradation-related terms (e.g., degradation rate, power loss, performance ratio). The complete keyword set is provided in the Supporting Information (SI) Section A.

This initial query yielded metadata for 20,173 publications from Scopus and 6,947 EU PVSEC contributions (27,120 in total). Given the broad keyword definition, not all retrieved records were directly relevant. To refine the dataset, we applied GPT-6.1 Sol to screen the titles, abstracts, and keywords of the records, retaining only studies pertinent to degradation analysis. After this filtering step, the dataset was reduced to 2,603 publications (1,891 from Scopus and 712 from EU PVSEC). Then, we downloaded the full texts of these papers via publisher APIs and manual retrieval in PDF format. Rather than relying on HTML or plain text, we used PDFs to preserve figures and tables, which might contain relevant information for extraction and help reduce the risk of missing degradation data.

## 2.2 Structured information extraction

Using these PDF files, we then employed Claude Opus 5.5 [20], a large language model that supports direct analysis of PDF files, to extract structured information through a carefully designed prompt. The extraction process captures all reported data points for each relevant field in the paper. Each record covers eight categories of information: paper metadata, installation metadata, PV module information, PV system information, field performance, measurement and data quality, faults and stressors, and reversible losses. Paper metadata were taken from the bibliographic record, and the other seven categories were extracted by the LLM. The key fields are summarized in Table 1. The full prompt is presented in SI Section B. For certain fields (e.g., PV technology), a predefined list of options was provided to standardize the output. For every extracted value, we requested both the verbatim supporting text with its page number and the normalized (converted) value. This approach facilitates validation against the source content.

Table 1 Main categories and keys extracted from the publications using the LLMs. The extraction schema captures paper metadata, installation characteristics, PV module and system information, field performance, measurement and data quality, faults and stressors, and reversible losses. Each normalized value is stored with a verbatim supporting quote and page number. The full schema of 65 keys is given in SI Table S3.

| Category | Keys | Category | Keys |
| --- | --- | --- | --- |
| Paper metadata | • DOI<br>• Title<br>• Year<br>• Publication type | Installation metadata | • Location (latitude/longitude)<br>• Location provenance<br>• Country<br>• Start year<br>• Duration in years<br>• Scope of study |
| PV module information | • PV technology<br>• PV module nominal power<br>• Bifacial | PV system information | • System capacity in Watts<br>• Capacity basis (DC/AC)<br>• Number of modules<br>• Mounting |
| Field performance | • Annual power degradation rate<br>• Rate provenance<br>• Power degradation metric<br>• Degradation analysis method<br>• Source of initial power value | Measurement & data quality | • Measurement approach<br>• Measurement correction<br>• Data preprocessing steps<br>• Uncertainty reported |
| Faults & stressors | • Observed faults<br>• Author-attributed (causal) faults<br>• Climate stressors<br>• Extreme weather events | Reversible losses | • Reversible losses (soiling, snow, shading)<br>• Effect on degradation rate |

## 2.3 Data validation and correction

Each extracted record was then validated against its source PDF. In a first validation pass, Claude Opus 5.5 re-read each paper together with its extracted records. Every proposed value had to be supported by a verbatim quote, which was checked automatically against the PDF text, and simple consistency checks computed beforehand (e.g., annual rate versus total loss and duration, start and end years versus duration, and the sign of the rate) had to be resolved by the model. Every record whose stored value was not supported by its source text was then checked manually against the PDF, and explicit inclusion rules were applied: values cited from other studies, model inputs or simulations, laboratory or accelerated tests, Isc-only or optical losses, rates relative to another technology or string, and non-power metrics were excluded.

To quantify the extraction accuracy, we built a reference dataset of 303 randomly selected papers with 459 records (SI Section D). GPT-6.1 Sol [21] independently re-extracted every field data point of these papers from the PDFs without access to the Claude Opus 5.5 output. All discrepancies between the two extractions were manually reviewed and resolved against the original PDFs. Compared with the reference dataset, the extraction achieved accuracies of 95.9% for degradation rate, 97.5% for PV technology, 97.5% for study scope, and 99.3% for country, where a degradation rate was counted as correct when it agreed with the reference value within 0.05%/year. The most common error in degradation rate extraction was using the midpoint of a reported range instead of the group mean. Further details of the validation procedure are provided in Section D of the SI. Through this validation and curation process, we established a database comprising 2,113 validated degradation records from 655 papers (SI Table S10 lists the records and papers removed at each step).

## 2.4 Data filter

To analyze field degradation from multiple perspectives, we applied data filters based on three key criteria, as shown in Fig. 1: (1) availability of PV technology, (2) availability of measurement duration, and (3) availability of location data with valid latitude (−90° to 90°) and longitude (−180° to 180°). After applying these filters, 1,607 data points with complete and valid field-performance information were retained, drawn from 498 papers. Compared to existing PV degradation review studies [9], [12], [13], this study includes a larger number of publications (655 papers) and covers a broader time span, with the publication years of the source papers compared in Fig. S2 of the SI.

Different subsets of the database are used for specific analyses, with their selection criteria and record counts summarized in Table 2. The full database contains 2,113 records with reported degradation rates, while the complete-information set includes 1,607 records with available PV technology, study duration, and geographic coordinates for comprehensive data characterization. The rate-distribution set (n = 1,401) excludes studies lasting one year or less, records involving reversible losses, and extreme degradation rates below −10%/year to characterize representative long-term degradation. The factor-comparison set (n = 970) further requires an identifiable PV technology class and geographic coordinates for climate zone assignment. This set is used for the factor comparisons in Sections 3.2 and 3.4–3.6. A complete list of record sets used in Section 3 is provided in SI Table S4.

Table 2 **Main record sets used for degradation rate distribution and factor comparisons.** Check marks indicate the selection criteria applied to each record set, while dashes indicate criteria that are not required. Climate zones are assigned from geographic coordinates using the PVCZ classification. For the factor-comparison set, PV technology must be assignable to a single technology class, with records labelled only as c-Si retained as a separate class.

| Record set | Rate | PV tech. | Duration | Location | Duration > 1 yr | No reversible losses | Rate ≥ −10 %/yr | Records |
|---|---|---|---|---|---|---|---|---|
| Full database | ✓ | – | – | – | – | – | – | 2,113 |
| Complete information | ✓ | ✓ | ✓ | ✓ | – | – | – | 1,607 |
| Rate distribution | ✓ | – | ✓ | – | ✓ | ✓ | ✓ | 1,401 |
| Factor-comparison set | ✓ | ✓ | ✓ | ✓ | ✓ | ✓ | ✓ | 970 |

# 3 Global PV field degradation analysis

This section presents a comprehensive analysis of global PV field degradation from multiple perspectives. We first provide an overview of the degradation rate distribution (Section 3.1) and check whether each factor's pattern persists after adjusting for the others (Section 3.2). Then, the effect of each factor is evaluated in turn: the measurement duration (Section 3.3), climate zone (Section 3.4),

PV technology (Section 3.5), and fault occurrence (Section 3.6). For each factor, degradation rates are compared across groups of studies. These groups also differ in other factors, so the comparisons are differences between groups of studies rather than isolated effects of single factors. 95% confidence intervals are obtained from 2,000 bootstrap resamples of papers.

## 3.1 Degradation rate overview

The distribution of the extracted PV degradation dataset is presented in Fig. 2. The map shows the 1,607 records with complete information (Section 2.4) at 467 locations, providing broad global coverage. Continental representation is dominated by Asia (34%), followed by Europe (27%) and North America (19%), while Africa (13%), South America (4%), and Oceania (3%) are comparatively less represented.

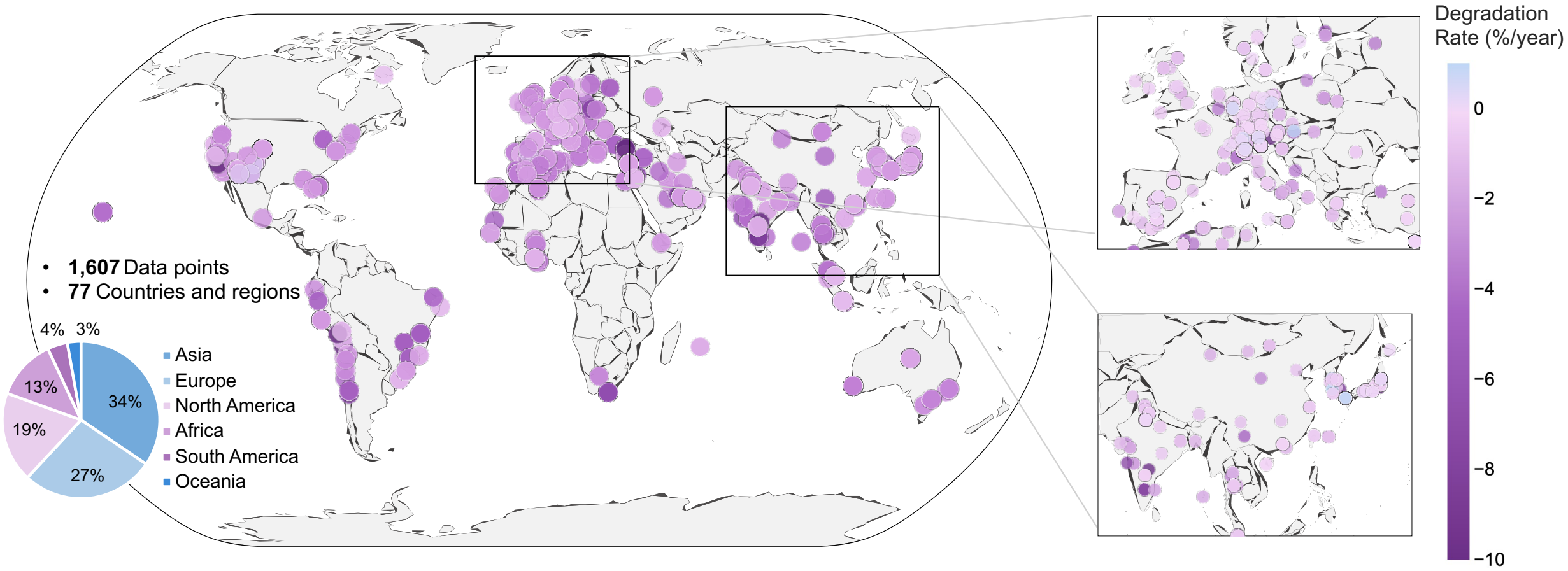

Fig. 2 **Global distribution of the 1,607 PV degradation data points with complete information in the database.** Marker color encodes the annual degradation rate (%/year), from near-zero (light) to severe degradation (dark purple). Insets enlarge the densely sampled regions of Europe (top) and South/East Asia (bottom). The pie chart inset shows the continental breakdown of data points: 34% from Asia, 27% from Europe, and 19% from North America.

To characterize representative long-term PV degradation, we applied three filters before calculating the summary statistics: (1) excluded records in which the reported degradation rates included reversible losses, such as soiling, shading, or snow accumulation, as these represent temporary performance losses rather than permanent module degradation; (2) excluded studies with durations of one year or less to minimize the influence of early-life transients; and (3) excluded 28 records with extreme degradation rates below −10%/year, as these may reflect catastrophic failures rather than gradual degradation and could disproportionately influence the overall statistics. After applying these filters, 1,401 records remained for the degradation rate distribution analysis, as shown in Fig. 3.

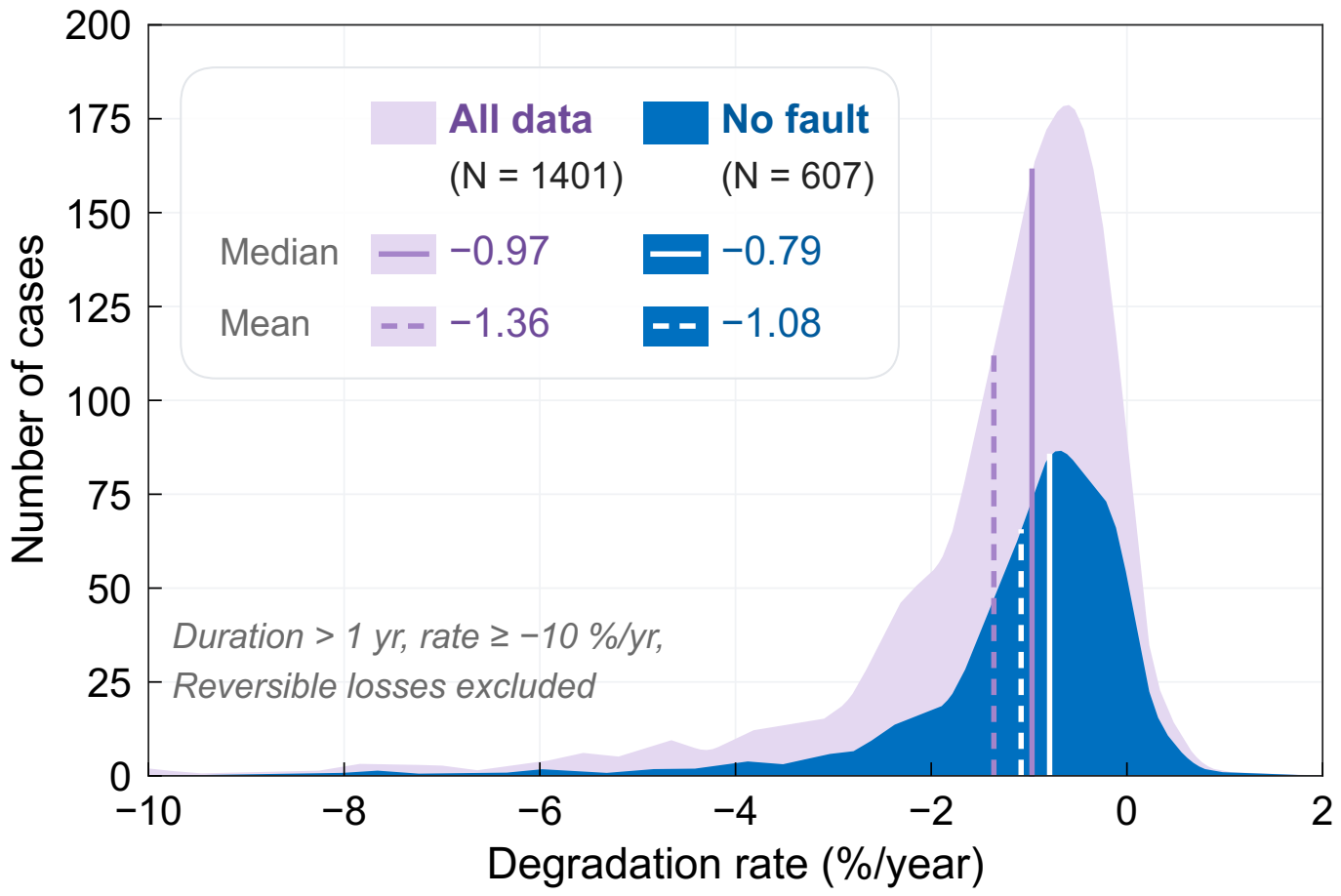

Fig. 3 **Distribution of field PV degradation rates.** Distribution of reported degradation rates after excluding reversible losses, studies with durations of one year or less, and rates below −10%/year (n = 1,401). The overall median and mean degradation rates are −0.97%/year and −1.36%/year, respectively. Records without reported faults (n = 607) exhibit less severe degradation, with a median of −0.79%/year and a mean of −1.08%/year.

The global median degradation rate is −0.97%/year (95% CI: −1.03 to −0.89%/year), with a mean of −1.36%/year (95% CI: −1.48 to −1.24%/year). Weighting each paper equally gives a median of −1.00%/year. Records without reported faults (n = 607) exhibit less severe degradation, with a median of −0.79%/year (95% CI: −0.90 to −0.70%/year) and a mean of −1.08%/year. When grouped by study scope, module-level records (n = 866) show a median degradation rate of −1.00%/year, comparable to −0.90%/year for system-level records (n = 535). A detailed comparison is provided in Section G of the SI.

The overall median rate is consistent with recent literature-based syntheses, including Straub-Mück et al. [12] (median −0.94%/year, mean −1.1%/year) and Chen et al. [13] (median −1.00%/year, mean −1.27%/year). Some previous studies report less severe degradation rates. For example, the literature-based compendium by Jordan et al. [9] reported a median of −0.5 to −0.6%/year (mean −0.8 to −0.9%/year) for crystalline silicon technologies, whereas crystalline silicon records in our rate-distribution set have a median of −0.83%/year (95% CI: −0.94 to −0.73%/year). Similarly, the PV Fleet Performance Data Initiative reported a median system performance loss rate of −0.75%/year across more than 7.2 GW of PV installations [22]. The median degradation rate for records without reported faults in our dataset (−0.79%/year) is close to this fleet-level estimate, suggesting that records with reported faults, which account for 57% of the records in this set, contribute to the more negative overall median observed in our literature-based dataset. This difference may partly reflect a publication selection effect, whereby studies of faulty or underperforming systems are disproportionately represented in the literature.

## 3.2 Mixed-effects analysis of multiple factors

The degradation rate is associated with several factors at once, and these factors are correlated across studies, so each stratified comparison in Sections 3.4–3.6 may partly reflect the others. To check whether each pattern persists after adjusting for the other factors, we fitted a linear mixed-effects model to the factor-comparison set (970 records from 333 papers, Table 2). The model includes

PV technology, temperature and humidity zone, seven fault groups, study duration, mounting type, and study scope. A random intercept per paper keeps papers with many records from counting as many independent observations.

PV technology, reported faults, and climate each remain significant in likelihood-ratio tests, both on the reported rates ($p \leq 9 \times 10^{-4}$) and after a rank-based transform that limits the influence of extreme rates ($p < 10^{-5}$). The association with study duration is much weaker after the transform ($p = 9 \times 10^{-6}$ on the reported rates, against $p = 0.04$ after the transform), so it rests mainly on a few extreme rates. Mounting type is of borderline significance ($p = 0.05$ on the reported rates and 0.06 after the transform), and study scope is not significant ($p = 0.92$ and 0.49; SI Section H, Table S6, Fig. S4). PV technology, faults, and climate thus show the clearest associations with the degradation rate, whereas, among studies longer than one year, study duration, mounting type, and study scope show weak or no association.

## 3.3 Degradation rate vs duration of measurement

Study duration can influence the estimated degradation rate, particularly when degradation is nonlinear over time. We therefore examine the distribution of reported degradation rates in five study-duration bins (≤1, 1–3, 3–5, 5–10, and >10 years) in Fig. 4.

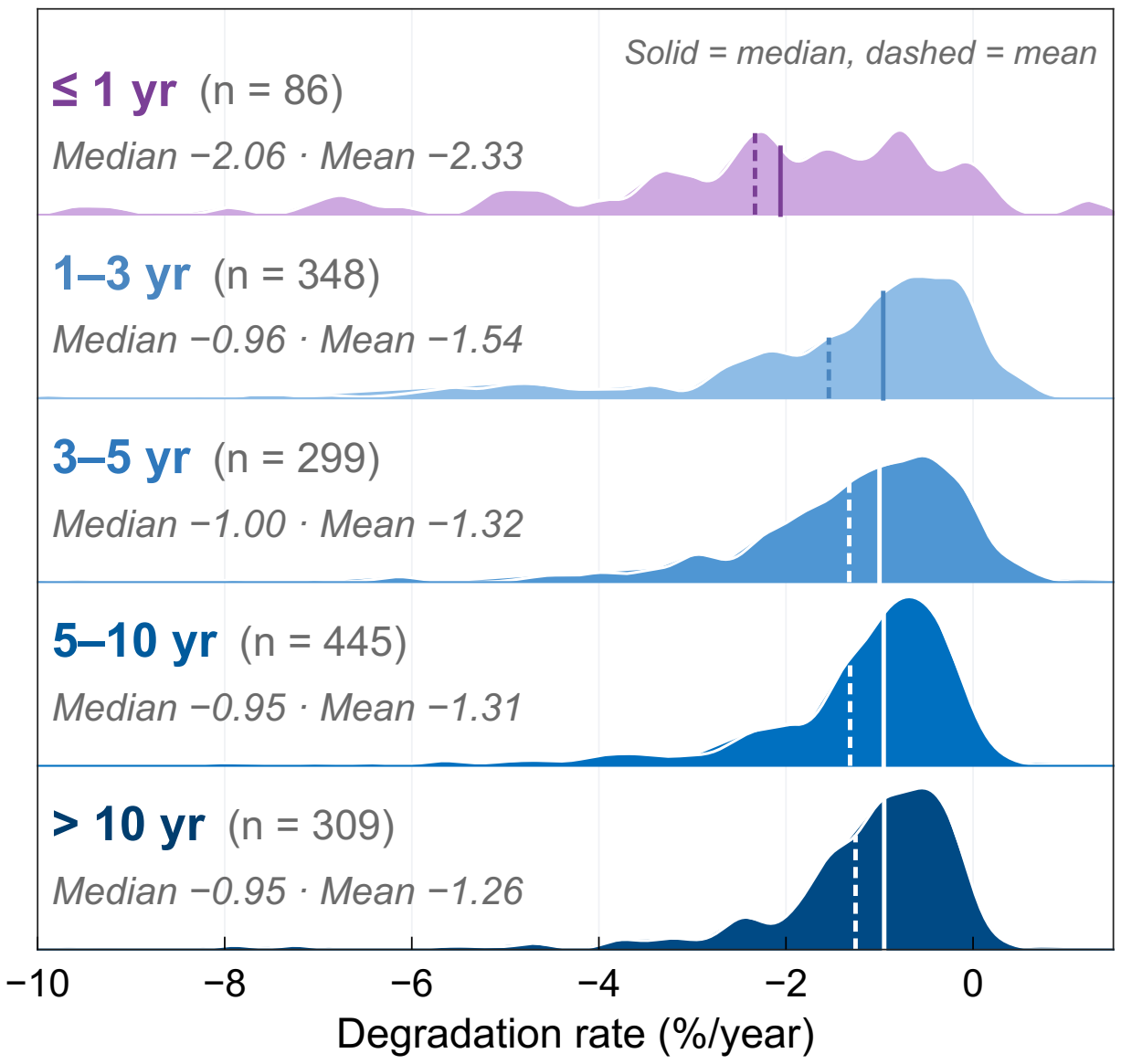

Fig. 4 **Study duration and its effect on reported degradation rate.** Distribution of degradation rates in five study-duration bins (1,487 records); solid lines show medians and dashed lines means. Studies of ≤1 year report more negative rates (median −2.06, mean −2.33 %/year) than longer studies (median −0.95 to −1.00 %/year). This difference may be partly attributed to early-life degradation mechanisms, such as LID, and faults such as PID, which can develop over months to years. Annualizing these losses over short observation periods can lead to disproportionately high degradation rates.

From Fig. 4, a clear duration-dependent bias emerges for the shortest studies. Specifically, studies with duration ≤1 year report substantially more negative degradation rates (median −2.06 %/year, mean −2.33 %/year) than longer studies, whose medians range only from −0.95 to −1.00 %/year across the 1–3, 3–5, 5–10, and >10-year bins.

Among studies longer than 1 year, the mean becomes less negative with duration (from −1.54 %/year for 1–3 years to −1.26 %/year for more than 10 years), indicating that shorter studies contribute more of the extreme rates. This disparity reflects early-life loss mechanisms. In crystalline silicon, PID can cause large losses within the first months [23]. Amorphous silicon loses efficiency through the Staebler–Wronski effect during the first months of operation before stabilizing [24]. When such losses are annualized over a short measurement period, the yearly rate becomes very large. In subsequent factor comparisons, we therefore use only studies longer than one year.

## 3.4 Degradation rate vs climate zone

Unlike conventional climate classifications, such as Köppen–Geiger [25], which broadly categorize climates into groups such as arid, tropical, temperate, and polar, we adopt the PV degradation climate zones (PVCZ) framework [26], specifically developed to characterize environmental conditions relevant to PV degradation. Each PV site is assigned climate zones based on its geographic coordinates (latitude and longitude), with temperature zones (T1–T10) representing increasing equivalent module temperatures and humidity zones (H1–H5) representing increasing humidity levels. The geographic distribution of sites across temperature and humidity zones is shown in Fig. 5 (a) and (b), respectively. The corresponding degradation rate distributions are presented in Fig. 5 (c) and (d).

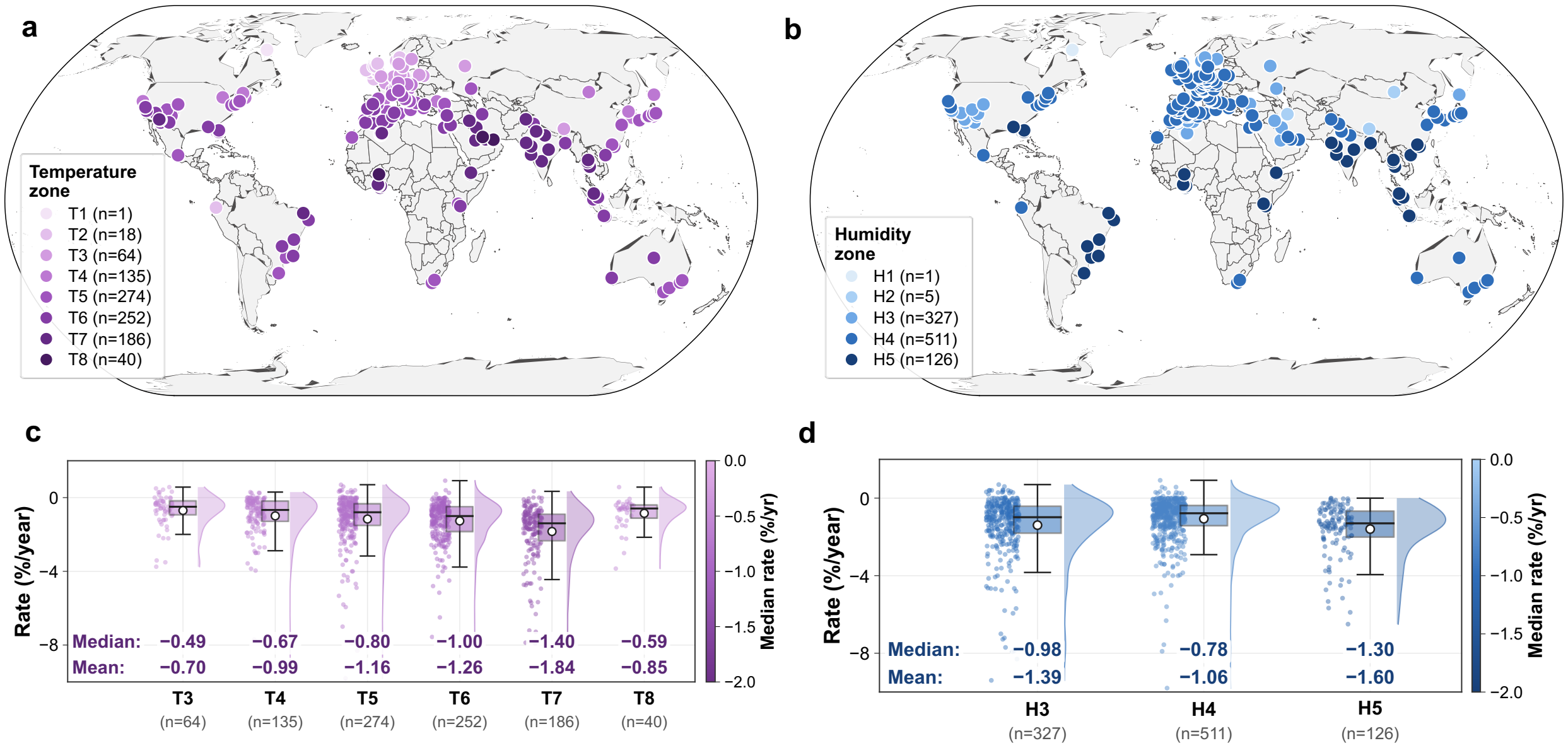

Fig. 5 **Degradation rate by PV climate zone.** (a) Temperature zones and (b) humidity zones of the sites (970 records). Most sites are located in temperature zones T5 and T6 and humidity zones H3 and H4. Zones with limited records (T1, T2, H1, and H2) are excluded from (c) and (d). (c) Degradation rate by temperature zone, becoming more negative toward hotter zones, from T3 (median −0.49%/year) to T7 (median −1.40%/year), with a less severe median in T8 (−0.59%/year). (d) Degradation rate by humidity zone, with no consistent trend (median −0.98, −0.78, and −1.30%/year in H3, H4, and H5).

As shown in Fig. 5, most PV sites in the factor-comparison set are in hotter temperature zones T5 (28%) and T6 (26%), followed by T7 (19%) and T4 (14%), and in humidity zones H4 (53%) and H3 (34%). Degradation becomes progressively more severe toward hotter temperature zones, with median rates decreasing from −0.49%/year in T3 to −0.67, −0.80, and −1.00%/year in T4–T6, respectively, and reaching −1.40%/year in T7 (95% CI: −0.72 to −0.35%/year for T3 and −1.60 to −1.22%/year for T7). Zone T8, with fewer records from fewer papers (40 records from 11 papers), shows a less severe median rate (−0.59%/year), so the consistent trend is observed across T3–T7. More severe degradation in hotter climates may result from thermally activated processes, thermal cycling, and elevated ultraviolet exposure, which accelerate material degradation [27]. The zones also differ in the technologies, module ages, and measurement practices of the studies they contain. Humidity shows no consistent trend: median rates are −0.98, −0.78, and −1.30%/year in humidity zones H3, H4, and H5, respectively.

## 3.5 Degradation rate vs PV technology

The technology distribution is shown in Fig. 6 (a), where crystalline silicon dominates (multi-c-Si 32%, mono-c-Si 29%, and unspecified c-Si 13%), followed by thin-film technologies (a-Si 9%, CIGS 9%, CdTe 4%) and HJT (heterojunction technology) (4%). Degradation rates stratified by technology are presented in Fig. 6 (b).

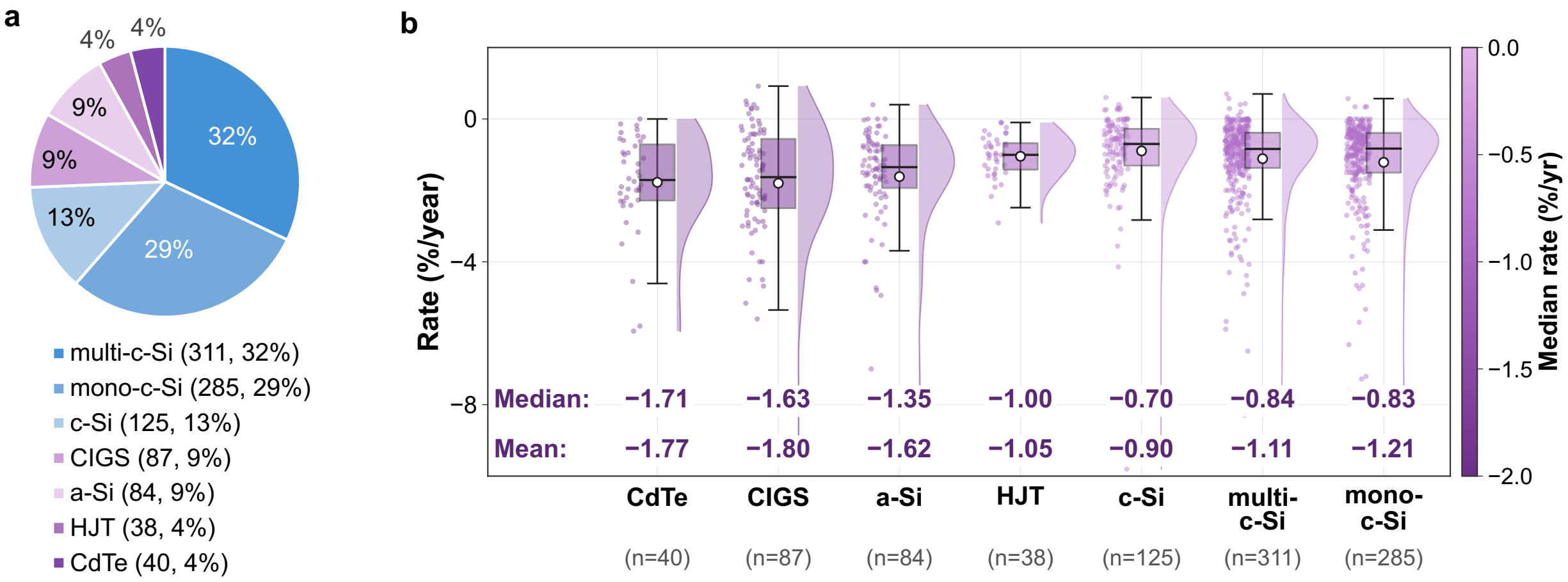

Fig. 6 **Degradation rate by PV technology.** (a) PV technology distribution (970 records). Crystalline silicon dominates (multi-c-Si 32%, mono-c-Si 29%, unspecified c-Si 13%), followed by thin-film technologies (a-Si, CIGS, CdTe) and HJT. (b) Degradation rate by technology. Thin-film technologies show substantially more negative rates (median −1.35 to −1.71 %/year) than crystalline silicon (median −0.70 to −0.84 %/year), with HJT in between (−1.00 %/year).

A clear performance hierarchy emerges across technology families. Thin-film technologies show the most severe degradation, with median rates of −1.71 %/year for CdTe and −1.63 %/year for CIGS, followed by −1.35 %/year for a-Si. In contrast, crystalline silicon exhibits lower degradation rates, with medians of −0.83 %/year for mono-c-Si, −0.84 %/year for multi-c-Si, and −0.70 %/year for records labelled only as c-Si, while HJT lies in between (−1.00 %/year, 95% CI: −1.20 to −0.76 %/year) and overlaps with crystalline silicon within uncertainty.

These cross-study gaps could partly reflect where and how each technology was studied, because the technology groups also differ in climate, module age, and measurement practice. To limit these differences, we compare technologies measured at the same site within one study, where the measurements usually share one analysis protocol and one climate (Table 3). For each study in the factor-comparison set that reports crystalline silicon (mono-c-Si, multi-c-Si, or c-Si) alongside another technology at the same site (same site name and coordinates within 0.05°), we subtract the site median of crystalline silicon from that of the other technology (68 papers; SI Section H). CdTe, CIGS, and a-Si degrade faster than crystalline silicon at the same site, with median differences of −0.65 to −1.02%/year (negative in 80% to 92% of comparisons), and their intervals stay below zero when each test site counts once (SI Table S7). For HJT, the median difference is −0.33%/year (95% CI: −0.42 to −0.10%/year), but its interval includes zero when each test site counts once (−0.53 to 0.05%/year). The thin-film gap seen across studies therefore persists within studies, whereas the smaller difference for HJT is less certain.

Table 3 **Degradation rate differences between technologies measured at the same site within one study.** Each comparison subtracts the site median of crystalline silicon (c-Si: mono-c-Si, multi-c-Si, and unspecified c-Si) from that of CdTe, CIGS, a-Si, or HJT within one study. Negative values indicate faster degradation than c-Si. Confidence intervals (95%) come from 10,000 bootstrap resamples of test-site clusters (sites of different studies within 0.2°). The last column gives the share of comparisons with a negative difference.

| Technology pair (same site and study) | Site comparisons | Papers | Test sites | Median difference (95% CI), %/year | Negative share |
| --- | --- | --- | --- | --- | --- |
| CdTe vs. c-Si | 25 | 21 | 16 | −0.92 (−1.22 to −0.35) | 92% |
| CIGS vs. c-Si | 34 | 31 | 25 | −1.02 (−1.51 to −0.14) | 82% |
| a-Si vs. c-Si | 40 | 40 | 29 | −0.65 (−0.90 to −0.22) | 80% |
| HJT vs. c-Si | 32 | 30 | 19 | −0.33 (−0.42 to −0.10) | 75% |

Earlier studies have also reported widely varying thin-film degradation [9], [12], [13], [28], [29]. This technology dependence agrees with a recent meta-analysis identifying cell technology as a determinant of degradation [12] and a global compendium reporting the highest rates for second-generation thin-film technologies [13]. One likely reason is that thin-film modules often lose power rapidly during early operation before stabilizing. The duration filter removes short studies but not the first year of longer ones, so this initial loss remains in the rates of studies that start at commissioning [30]. In contrast to these within-study differences, operational PV Fleet data show no statistical difference in performance loss rate between tracked CdTe systems (235 inverters at 6 sites, 381 MW; median −0.61%/year) and tracked silicon systems (252 inverters at 37 sites, 124 MW; median −0.76%/year) [22]. For HJT, Straub-Mück et al. [12] estimated degradation 0.33 percentage points less severe than crystalline silicon, although HJT entered few of their candidate models (inclusion probability 0.34). Overall, thin-film modules degraded faster than crystalline silicon in the published field studies, both across and within studies.

## 3.6 Degradation rate vs faults

Reported faults are another important factor associated with PV degradation rates. Fig. 7 presents (a) the distribution of reported faults, (b) their frequencies, (c) co-occurrence patterns, and (d) associations with degradation rates.

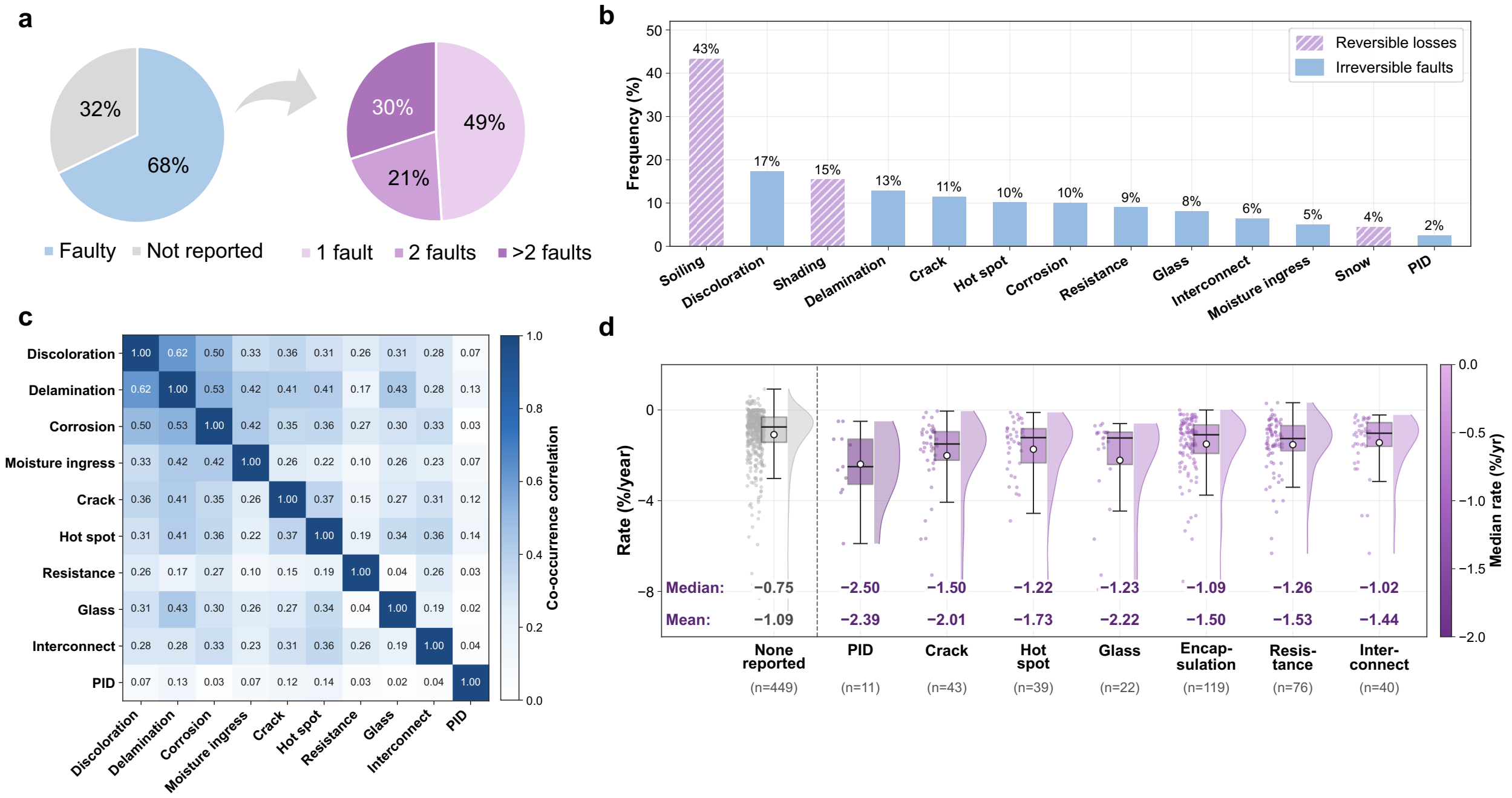

Fig. 7 **Fault frequency, co-occurrence, and effect on degradation rate**. Panels (a)–(c) use the fault-description set (1,343 records from 423 papers), whereas panel (d) uses the factor-comparison set (970 records from 333 papers). (a) Fault distribution. 68% of records report at least one fault or reversible loss. Among these, 51% report two or more, indicating frequent fault co-occurrence. (b) Fault frequency (reversible and irreversible types). Soiling (43%) is the most common overall, while discoloration, delamination, and crack are the top three irreversible faults. (c) Fault co-occurrence. Encapsulation faults (discoloration, delamination, corrosion) strongly correlate ($r = 0.50$ to $0.62$), whereas PID and resistance are largely independent. (d) Rate by fault presence. PID (median −2.50 %/year, $n = 11$) and crack (−1.50) exhibit the most negative rates, compared with −0.75 %/year for records reporting no faults. Records whose faults were not attributed by the authors to the power loss, or fall outside these seven groups, are not shown.

In the fault-description set (1,343 records), 68% of records report at least one fault or reversible loss. Among these records, 49% report one condition, 21% report two, and 30% report three or more, indicating frequent co-occurrence. Reported conditions are classified as reversible losses (e.g., soiling and shading) or irreversible faults (e.g., discoloration, delamination, and cracking). Soiling is the most frequently reported condition (43%), while discoloration (17%), delamination (13%), and cracking (11%) are the most common irreversible faults. Because reversible losses represent temporary performance reductions that may be recovered through natural processes or maintenance, records whose reported degradation rates include these losses are excluded from the subsequent degradation rate analyses.

From the fault co-occurrence correlation matrix presented in Fig. 7 (c), the encapsulation-related faults (discoloration, delamination, corrosion) display strong inter-correlation ($r = 0.50$ to $0.62$), suggesting common moisture-ingress root causes or accelerated cross-degradation pathways. Comparatively, PID and resistance faults are more independent of the other faults ($r \leq 0.30$). Thus, we aggregate encapsulation-related faults (discoloration, delamination, corrosion, moisture ingress) and examine degradation rates stratified by author-attributed fault type in Fig. 7 (d).

As shown in Fig. 7 (d), PID is associated with the most severe degradation (median −2.50%/year, 95% CI: −3.51 to −1.28%/year), followed by cracking (−1.50%/year, 95% CI: −1.77 to −1.07%/year), while other fault types exhibit median rates ranging from −1.02 to −1.26%/year. The particularly severe degradation associated with PID is consistent with its potential to cause substantial power losses within a few years of operation [23]. While some PID-induced losses may be reversible through specialized mitigation measures, such as reverse-bias treatment, others can result in permanent degradation [31], both of which may be reflected in the reported degradation rates.

# 4 Discussion

The degradation trajectory for PV modules is typically nonlinear, following a bathtub-like pattern with elevated early-life losses, a stable steady-state period, and an accelerating wear-out stage [32]. Characterizing an entire lifetime by one linear rate can therefore misrepresent both early and late behavior, with economic consequences such as premature warranty claims or false maintenance alerts [33].

As this database is constructed from published literature, it shares the potential publication bias inherent in literature-based PV degradation studies. Systems exhibiting unusual degradation, failures, or underperformance may be more likely to be investigated and reported than normally operating systems. While this bias may result in higher absolute degradation rates, the broad coverage of the database still enables meaningful comparisons and identification of relative degradation trends across PV technologies, climate zones, and fault conditions.

PV degradation rates are influenced not only by climate, PV technology, and fault conditions but also by the performance metrics and statistical methods used for their estimation. Common performance metrics include the performance ratio (PR) and temperature- and irradiance-corrected power, while statistical methods include year-on-year (YoY) analysis, ordinary least squares (OLS) regression, and classical seasonal decomposition (CSD). Previous studies have demonstrated substantial methodological variability. In a blind round-robin study, analysts evaluating the same PV system data initially disagreed on whether performance was degrading or improving, with discrepancies equivalent to 10% of lifetime energy yield [34]. Similarly, applying 27 combinations of performance metrics and statistical models to the same system yielded degradation rates deviating by up to approximately 80% from the ensemble estimate of −0.88%/year [35].

Despite this variability, uncertainty is rarely quantified in published studies, and about 60% of records in our database do not explicitly report the calculation method used. These records typically derive degradation rates from changes between initial and subsequent power measurements, which we interpret as broadly consistent with a linear trend. Consequently, the observed distribution of degradation rates reflects both actual PV performance variability and uncertainty introduced by differences in measurement and analysis methods.

Separating the contribution of individual factors remains challenging for three reasons. First, the factors are correlated: technologies, climates, and study designs are not evenly combined across studies. Second, the sample is limited, as many factor groups rest on few papers. Third, key information, such as the analysis method and maintenance history, is often unreported. We therefore combined several complementary approaches, including stratified comparisons, a mixed-effects model, and comparisons within individual studies. These approaches consistently identify which factors are associated with degradation, but with the available data they still cannot provide quantitative, accurate model-based estimates of each factor's effect or reliable predictions for individual PV systems.

LLMs offer an efficient approach to information extraction, reducing the processing time per paper from approximately 10–30 minutes of manual review by a PV expert to seconds in our experience. However, ensuring extraction accuracy remains challenging. Common errors include misclassifying module-level degradation rates as system-level rates, extracting the worst-performing module or the midpoint of a reported range instead of the group mean, and identifying the author's affiliation country rather than the test site location. Interpreting sign conventions presents another challenge, as some studies report degradation as a positive value rather than the conventional negative rate, requiring the LLM to determine the actual direction of power change. Fault attribution presents an additional limitation: although we distinguish faults explicitly linked to degradation by the authors from those merely observed, LLM extraction cannot establish whether these faults caused the reported degradation. Further improvements in extraction and validation methods could enhance the accuracy and reliability of literature-derived PV degradation databases.

# 5 Future work direction

To improve the consistency and comparability of future PV degradation studies, we recommend that authors report: (1) the statistical method used to estimate degradation rates (e.g., YoY, OLS, or CSD); (2) essential metadata, including measurement duration, performance metric (e.g., PR or corrected power), and baseline reference (initial field measurement or datasheet value); and (3) uncertainty estimates or confidence intervals, data filtering criteria, maintenance history, and major observed faults. Standardized reporting would facilitate more reliable comparisons across studies and support the development of robust data-driven models for PV reliability assessment. A proposed minimum reporting standard for field degradation studies is provided in SI Section J (Table S9).

Future work should focus on four directions. (1) Integrating operational field monitoring datasets from industry, utilities, and research organizations. As the current database is primarily literature-derived, it may be biased toward faulty or underperforming PV systems. Combining literature-derived and operational datasets would provide a more representative picture of real-world PV degradation. (2) Continuously expanding the database through automated LLM-assisted literature mining to improve temporal and geographic coverage. (3) Developing degradation prediction and reliability models using the expanded database, supported by independent validation datasets and standardized benchmarking frameworks. These models could complement tools such as PVDeg [36] and support lifetime prediction, maintenance scheduling, warranty estimation, techno-economic analysis, and climate-specific module selection. (4) Conducting controlled benchmarking studies using identical PV modules, standardized measurement protocols, and consistent data analysis across diverse climate zones. Such studies, requiring coordinated international collaboration, would help isolate the contributions of individual degradation factors and improve understanding of their underlying mechanisms.

# 6 Conclusion

This study presents an open-source global PV field degradation dataset comprising 2,113 records compiled through large language model (LLM)-assisted literature mining. We examined the associations between reported degradation rates and PV technology, climate, measurement, and fault-related factors. After excluding reversible losses and short-duration studies, the median degradation rate was −0.97 %/year (mean −1.36 %/year). After adjusting for the other factors in the model, PV technology, reported faults, and climate had the clearest associations with the reported degradation rate, whereas study duration, mounting type, and study scope had weak or no association. Thin-film technologies (CIGS and CdTe) showed more negative rates (median: −1.6 to −1.7 %/year) than crystalline silicon modules (median: about −0.8 %/year). Measured at the same site within one study, CdTe and CIGS still degraded 0.9 to 1.0 %/year faster than crystalline silicon. Among reported faults and losses, soiling was the most prevalent (43%), whereas PID and cracks were associated with the most negative rates (median: −1.5 to −2.5 %/year). Degradation rates became more negative from temperature zone T3 to T7, whereas humidity showed no consistent trend.

Beyond these findings, the dataset offers practical value for PV planning and deployment. By providing historical field performance, including degradation rates and prevalent failure modes, it can inform the selection of PV technologies and system configurations for new installations in comparable settings. In addition, it provides a benchmark dataset for developing and validating degradation prediction and reliability models for long-term PV performance forecasting.

# 7 Declaration of generative AI use

Claude Opus 5.5 and GPT-6.1 Sol were used as components of the data screening, extraction, and validation pipeline described in Section 2. The analysis code, figures, and tables were prepared with the aid of Claude Opus 5.5 and GitHub Copilot, and Claude assisted with the preparation of the manuscript. The authors reviewed all generated material and take full responsibility for the content of this article.

# 8 Data availability

The curated dataset, the extraction prompts, and the analysis code are openly available at https://github.com/baojiel/PV-LLM. An interactive web tool for exploring the data is available at https://pvtools.lbl.gov/field-degradation.

# 9 Acknowledgement

Lawrence Berkeley National Laboratory is funded by the DOE under award DE-AC02-05CH11231. This work was authored in part by the National Laboratory of the Rockies for the U.S. Department of Energy (DOE), operated under Contract No. DE-AC36-08GO28308. Funding provided by U.S. DOE Office of Critical Minerals and Energy Innovation (CMEI) Solar Energy Technologies Office (SETO) and as part of the Durable Module Materials Consortium 2 (DuraMAT 2) funded by the U.S. DOE Office CMEI SETO, Agreement 38259. The views expressed in the article do not necessarily represent the views of the DOE or the U.S. Government. The U.S. Government retains and the publisher, by accepting the article for publication, acknowledges that the U.S. Government retains a nonexclusive, paid-up, irrevocable, worldwide license to publish or reproduce the published form of this work, or allow others to do so, for U.S. Government purposes.